\documentclass[a4paper,11pt]{article}
\usepackage{pos}

\usepackage{graphicx}
\usepackage{amsmath}
\usepackage[dvipsnames]{xcolor}
\usepackage{hyperref}
\usepackage{cleveref}
\usepackage{booktabs}
\usepackage{physics}
\usepackage{dsfont}
\usepackage{tcolorbox}
\usepackage{enumitem}
\usepackage{graphicx}
\usepackage{subfig}
\usepackage{wrapfig}
\usepackage[export]{adjustbox}
\usepackage{setspace}
\usepackage{bbm}
\usepackage{bm}
\usepackage{orcidlink}
\usepackage{soul}
\usepackage{subcaption}
\usepackage{array}
\usepackage{multirow}
\usepackage[table]{xcolor}
\usepackage{caption}

\definecolor{llbl}{HTML}{DBE5F1}

\let\OLDthebibliography\thebibliography
\renewcommand\thebibliography[1]{
  \OLDthebibliography{#1}
  \setlength{\parskip}{1pt}
  \setlength{\itemsep}{0.4ex plus 0.2ex}
}

\newcommand{\smaller}[1]{{\mathchoice
  {\scalebox{1.1}{$\scriptstyle #1$}}
  {\scalebox{1.1}{$\scriptstyle #1$}}
  {\scalebox{1.1}{$\scriptscriptstyle #1$}}
  {\scalebox{0.8}{$\scriptscriptstyle #1$}}
}}

\newcommand{\EV}{{\rm ev}}
\newcommand{\W}{\smaller{\rm W}}
\newcommand{\R}{\smaller{\rm R}}
\newcommand{\TM}{\smaller{\rm TM}}
\newcommand{\IR}{\smaller{\rm IR}}
\newcommand{\UV}{\smaller{\rm UV}}
\newcommand{\LMA}{\smaller{\rm LMA}}
\newcommand{\gfi}{\gamma_{\scalebox{0.9}{$\scriptstyle 5$}}}

\newcommand{\down}{{\textstyle\mathstrut}}
\newcommand{\mev}{\mathrm{MeV}}
\newcommand{\gev}{\mathrm{GeV}}
\newcommand{\proj}[2]{T_{\vb*{#1}}^{#2}\,}

\title{Investigating Low-Mode Averaging Performance\\ using Twisted-Mass Fermions}
\ShortTitle{Investigating LMA Performance using Twisted-Mass Fermions}

\author[a,b]{Constantia Alexandrou}
\author[a]{Simone Bacchio}
\author*[b]{Antonio Evangelista}
\author[c]{Roberto Frezzotti}
\author[c]{Francesca Margari}
\author[d]{Francesco Sanfilippo}
\author[a]{Christian Schneider}

\affiliation[a]{Computation-based Science and Technology Research Center, The Cyprus Institute, 20 Kavafi Str., Nicosia 2121, Cyprus}
\affiliation[b]{Department of Physics, University of Cyprus, P.O. Box 20537, 1678 Nicosia, Cyprus}
\affiliation[c]{Department of Physics, University of Tor Vergata, Rome, Italy}
\affiliation[d]{INFN, Sezione di Roma Tre, Via della Vasca Navale 84, I-00146 Rome, Italy}

\emailAdd{evangelista.antonio@ucy.ac.cy}

\abstract{We investigate the performance of low-mode averaging (LMA) for light-quark-bilinear observables in lattice QCD with twisted-mass fermions at near-physical quark masses. Twisted-mass fermions offer a particularly interesting framework for studying LMA, as the twisted mass separates the mass dependence from the massless Wilson operator spectrum, simplifying the analysis of low-mode contributions to hadronic observables. We present a numerical study of the resulting variance reduction and its cost-effectiveness, focusing on the interplay between the low-lying spectrum and the efficiency of LMA. We also analyse the eigenvalue density of the massless Wilson operator and related spectral observables.}

\FullConference{
The 43rd International Symposium on Lattice Field Theory (Lattice 2026)
}

\begin{document}

\maketitle

\setlength{\abovedisplayskip}{5pt plus 2pt minus 2pt}
\setlength{\belowdisplayskip}{5pt plus 2pt minus 2pt}
\setlength{\abovedisplayshortskip}{2pt plus 1pt minus 1pt}
\setlength{\belowdisplayshortskip}{2pt plus 1pt minus 1pt}

\section{Introduction}

Low-mode averaging (LMA) is a well-established variance-reduction technique in lattice QCD, with applications dating back to the early 2000s~\cite{Neff:2001zr,Giusti:2004yp,DeGrand:2004qw,DeGrand:2005vb,Giusti:2005sx}. By explicitly isolating the contribution of low-lying modes of the Dirac operator, LMA can substantially reduce statistical uncertainties in correlation functions, particularly at large Euclidean time separations. This makes it especially valuable for current precision calculations, including the determination of the long-distance hadronic vacuum polarization contribution to the muon anomalous magnetic moment, where it has been used to address the rapidly increasing statistical noise of quark-bilinear correlation functions~\cite{Borsanyi:2020mff,Djukanovic:2024cmq,Boccaletti:2024guq,FermilabLatticeHPQCD:2024ppc,ExtendedTwistedMass:2026nbv}.

This proceeding is based on our recent work~\cite{Alexandrou:2026rca}, in which we investigated the performance of LMA on physical-point twisted-mass fermion ensembles generated by the Extended Twisted Mass Collaboration (ETMC). Twisted-mass fermions provide a particularly interesting framework for this study, as the twisted mass separates the quark-mass dependence from the spectrum of the massless Wilson operator. This property offers a useful perspective for understanding the effectiveness of LMA and its dependence on the low-mode-spectrum density. Here, we summarize the main outcomes of our study, focusing on the variance reduction achieved for quark-bilinear two-point correlation functions and the spectral properties underlying its performance.

\section{The spectrum of the twisted-mass operator}

Twisted-mass fermions introduce a mass term rotated in flavour space. At maximal twist, the Wilson mass is tuned to its critical value, yielding, in physical observables, automatic $\order{a}$ improvement and leaving the twisted mass parameter $\mu$ as the physical quark-mass parameter. The twisted mass Dirac operator reads as
\begin{equation}\label{eq:TMDirac}
D(\mu) = D_{\down\W} + i\gfi\,\mu \qq{with} D_{\down\W} = \left[\gamma\cdot \Tilde{\nabla} + W_{\mathrm{cr}}\right] \, ,
\end{equation}
where $D_{\down\W}$ is the massless $\gfi$-Hermitian Wilson--Dirac operator, comprising the hopping term $\gamma{\cdot} \Tilde{\nabla}$ and the diagonal Wilson mass term $W_{\rm cr}$ tuned to criticality, with an optional clover term.

\begin{figure}[tb]
\centering
\includegraphics[width=0.49\textwidth]{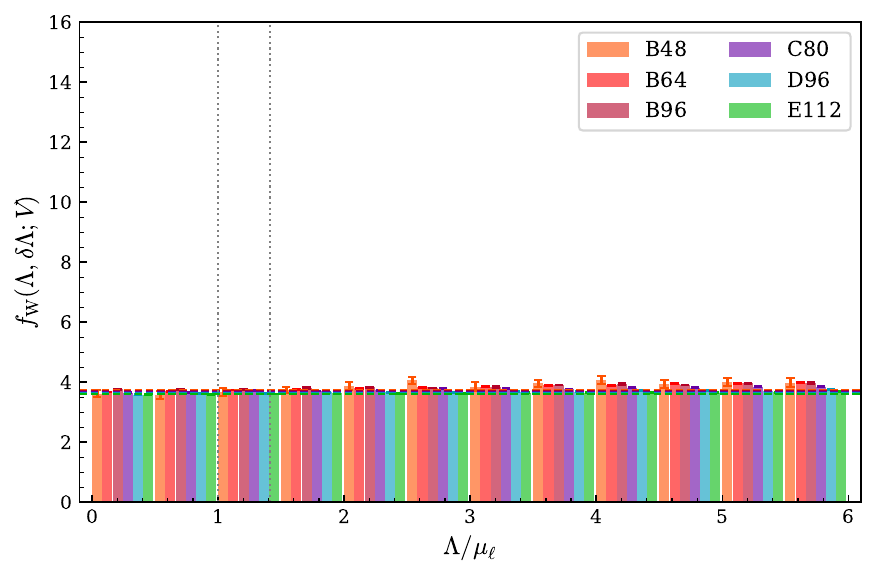}%
\includegraphics[width=0.49\textwidth]{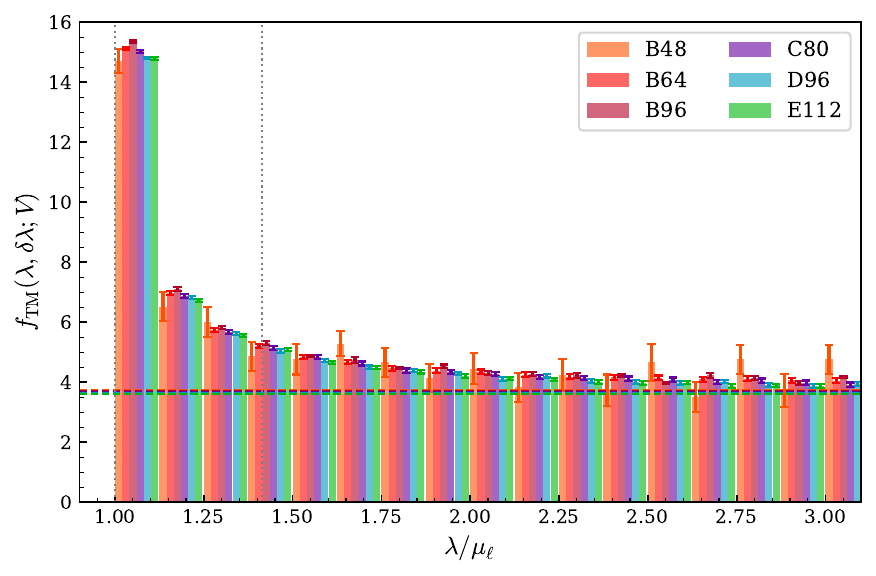}
\vspace{-0.3em}
\caption{
The left and right panels show $f_{\W}(\Lambda,\delta\Lambda;V)$ and $f_{\TM}(\lambda,\delta\lambda;V)$, representing the normalised density of absolute eigenvalues 
for the massless Wilson Dirac and Twisted-mass operators, respectively. We show the results for the six near-physical-pion-mass ensembles in Ref.~\cite{Alexandrou:2026rca}, represented by different colours. For the left panel $\delta\Lambda/\mu_\ell = 0.5$, while the right panel $\delta\lambda(\mu_\ell)/\mu_\ell = 0.125$. The horizontal dashed lines indicate the fitted values of $\bar{\rho}_{\W}$ for the respective ensembles. The vertical grey dashed lines mark the interval $[\mu_\ell,\sqrt{2}\mu_\ell]$ in both panels.
}
\label{fig:spectrum}
\end{figure}

A key feature of maximal twist is the separation of the quark-mass dependence from the spectrum of $D_{\down\W}$. Its Hermitian counterpart, $Q_{\down\W}$, exhibits an approximately constant near-zero spectral density in the thermodynamic limit, related to the chiral condensate through the Banks--Casher relation~\cite{Banks:1979yr}:
\begin{equation}
    Q_{\down\W} \equiv D_{\down\W} \gfi = Q_{\W}^\dagger\qquad\Longrightarrow\qquad Q_{\down\W} v_j = \Lambda_j v_j \qq{with} \Lambda_j \in \mathbb{R} \qq{and} \rho_{\!{\down\W}}(|\Lambda|) \simeq \frac{2\Sigma\,V}{\pi}\,,
\end{equation}
where $(\Lambda_j,v_j)$ are the eigenvalue--eigenvector pairs and $\rho_{\!{\down\W}}(|\Lambda|)$ is the near-zero density of eigenvalues of magnitude $|\Lambda|$, which depends on the physical volume $V$ beyond the chiral condensate~$\Sigma$. Using this relation, we determined the chiral condensate on four physical-point ensembles~\cite{Alexandrou:2026rca}, obtaining $\sqrt[3]{\Sigma_{\R}}=278.1(1)~\mev$ in the continuum limit for $N_f{=}2{+}1{+}1$ simulations at the isospin-symmetric QCD point defined by FLAG~\cite{FlavourLatticeAveragingGroupFLAG:2024oxs} and renormalized at $2~\gev$ in the $\overline{\mathrm{MS}}$ scheme. As shown in Fig.~\ref{fig:spectrum}, the near-zero density is approximately uniform throughout the infrared (IR) region relevant to light-quark propagators. The twisted-mass term then shifts the eigenvalues by $i\mu$, giving
\begin{equation}
    Q(\mu) \equiv D(\mu) \gfi \quad\Longrightarrow\quad S(\mu) =  D^{-1}(\mu) = \sum_{j=0}^{N_{\rm ev}} \frac{1}{\lambda_j(\mu)}\,\gfi v_j v^\dagger_j \qq{with} \lambda_j(\mu) \equiv \Lambda_j + i\mu
\end{equation}
where the modes are ordered by $|\Lambda_j|$, and the IR propagator $S^\IR$ is obtained by retaining the first $N_{\rm ev}^\IR$ modes. As motivated below, we include all modes satisfying $|\lambda_j(\mu)|\le \smaller{\sqrt{n_\IR^2+1}}\,\mu$. Assuming a uniform Wilson spectral density over this interval, their number approximately is
\begin{equation}\label{eq:IR_scaling}
   N_{\rm ev}^\IR \;\equiv\; N^\TM_{\rm ev}(\smaller{\sqrt{n_\IR^2+1}}\,\mu;V)  \;\equiv\;\! \int_{\mu}^{\smaller{\sqrt{n_\IR^2+1}}\,\mu} \!\!\!\!\!\!\!\!\!\!\rho_{\!{\down\TM}}(\abs{\lambda};V,\mu)\, \dd{\abs{\lambda}}
\;=\;\!\! \int_{0}^{n_{\IR}\mu}\!\!\!\!\!\!\rho_{\!\down{\W}}(|\Lambda|) \dd{|\Lambda|} 
\;\simeq\; n_{\down\IR}\mu\,V\,\frac{2\Sigma}{\pi}\,.
\end{equation}

\vspace{-1.05em}
\section{The structure of the IR contribution to meson two-point functions}

\begin{figure}
\centering
\includegraphics[width=\linewidth]{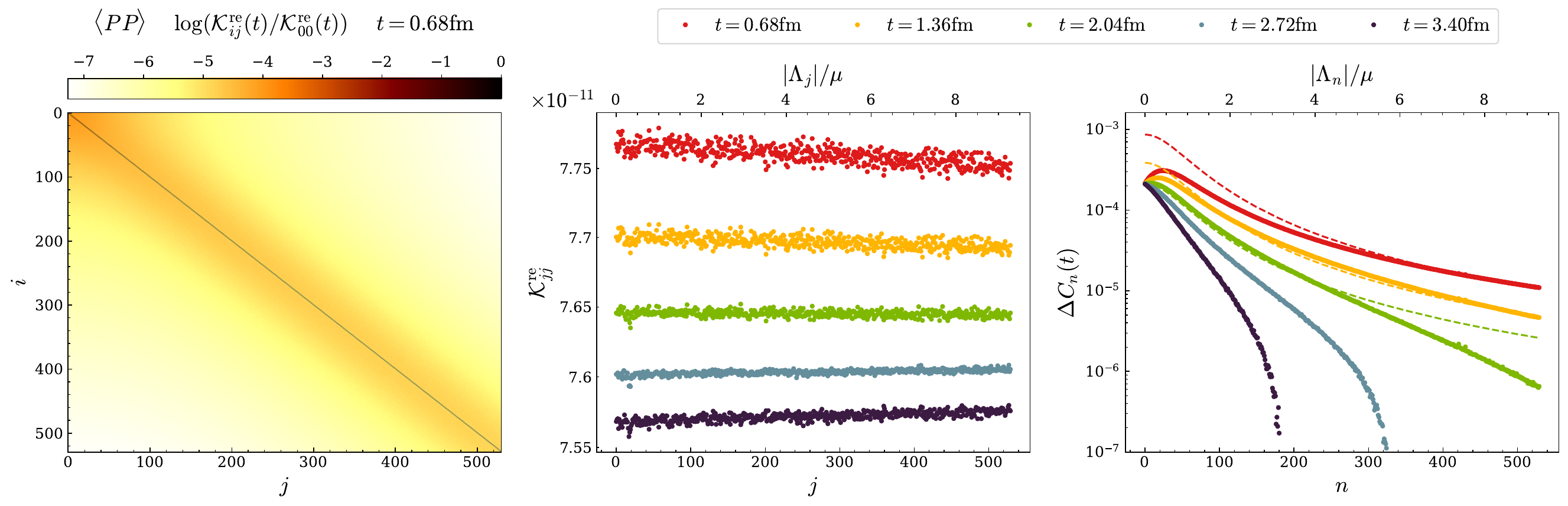}
\includegraphics[width=\linewidth]{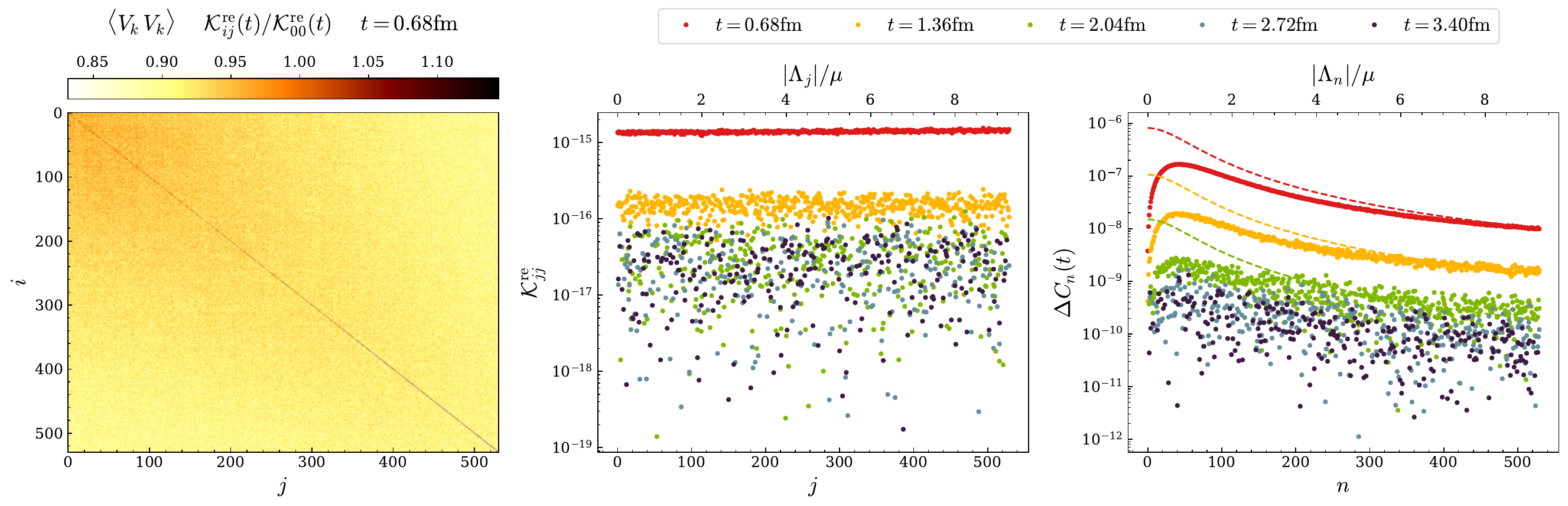}
\includegraphics[width=\linewidth]{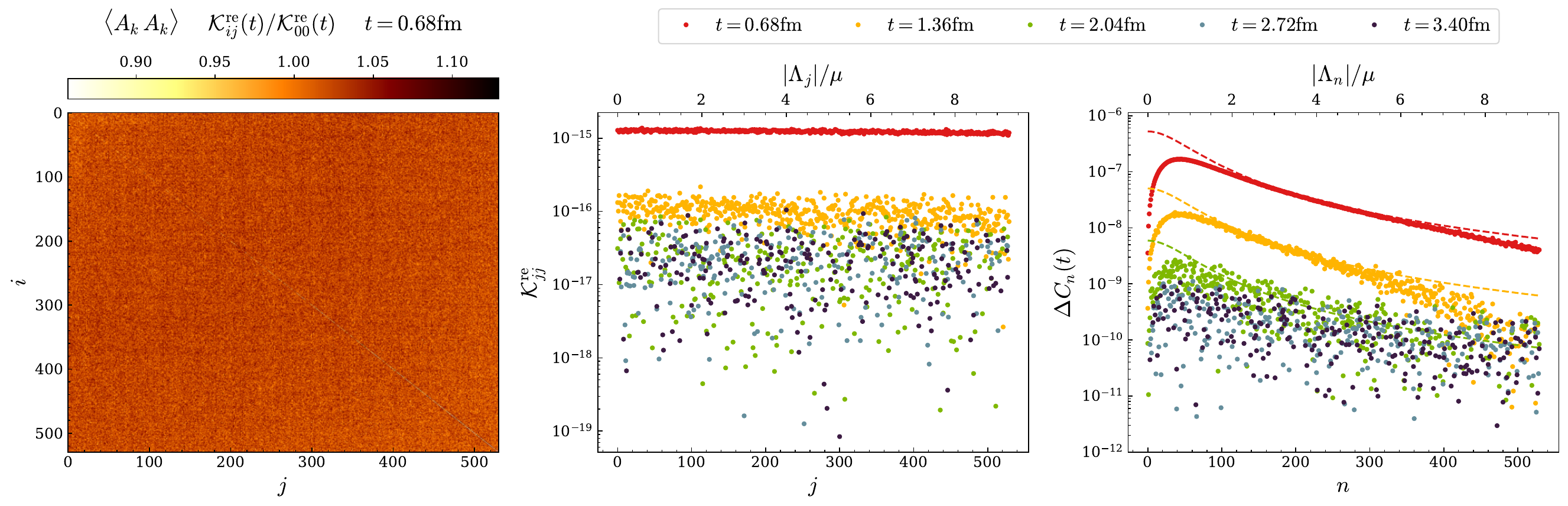}
\includegraphics[width=\linewidth]{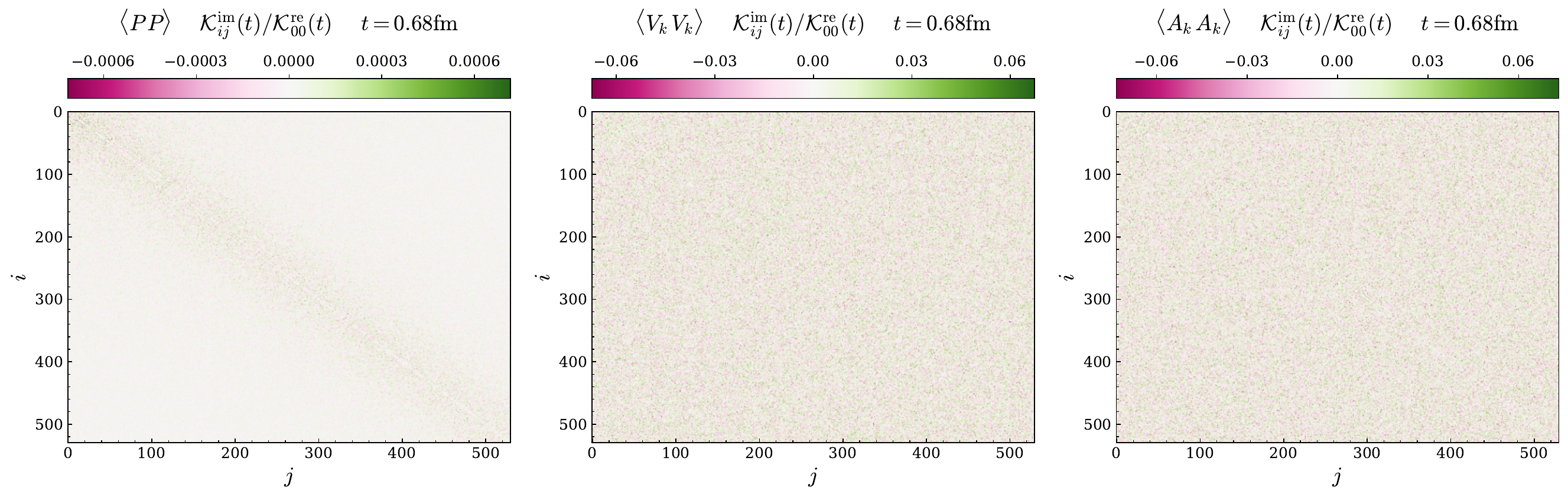}
\caption{\textit{Top three rows:} The pseudoscalar (first row), vector (second row), and axial (third row) correlation functions. From left to right, the \textit{leftmost column} shows the ensemble average of $\mathcal{K}^{\rm re}_{ij}/\mathcal{K}^{\rm re}_{00}$ at $t=0.68$\,fm (or $\log\big(\mathcal{K}^{\rm re}_{ij}/\mathcal{K}^{\rm re}_{00}\big)$ for the pseudoscalar); the \textit{middle column} shows the diagonal elements $\mathcal{K}^{\rm re}_{jj}(t)$ at the times indicated in the legend; and the \textit{rightmost column} shows the incremental contributions $\Delta C^{\IR}_n(t)$, defined in~Eq.~\eqref{eq:meson_corr_IR_delta}, at the same times. In the latter, the dashed lines are $C/(\Lambda_n^2+\mu^2)$ with an arbitrary coefficient $C$ depicted to guide the eye. \textit{Bottom row:} From left to right, the three panels show the imaginary part, $\mathcal{K}^{\rm im}_{ij}/\mathcal{K}^{\rm re}_{00}$, at $t=0.68$,fm for the pseudoscalar, vector, and axial correlation functions, respectively.\label{fig:corr}}
\end{figure}

We consider now the two-point correlation function of quark bilinears,
\begin{equation}\label{eq:corr_bil}
C(t,\vb*{p},\Gamma;\mu) \equiv 
\Tr\left[
\proj{p}{0} \gfi\Gamma\, S(\mu)\, \proj{p}{t} \Gamma\gfi\, S^{\dagger}(\mu)
\right]\qq{with}\,\proj{p}{\tau}(\vb*{x},t) \equiv \delta_{\tau t}e^{i\vb*{x}\cdot\vb*{p}}, 
\end{equation}
where $\proj{p}{\tau}$ projects onto momentum $\vb*{p}$ at timeslice $\tau$. We focus on the IR contribution, obtained by replacing the full propagator $S$ with its low-mode approximation $S^\IR$:
\begin{equation}\label{eq:corr_IR_bil}
C^{\IR}(t,\!\vb*{p},\!\Gamma;\!\mu)
= \sum_{i, j =1}^{N_{\EV}^\IR} \frac{\mathcal{K}_{ij}(t,\!\vb*{p},\!\Gamma)}{\lambda_i(\mu)\lambda_{\!j}^*(\mu)} 
\qq{with}
\mathcal{K}_{ij}(t,\!\vb*{p},\!\Gamma) = (v_i^\dagger\,\proj{p}{t}{\Gamma\gamma_5}\,{v_{\!j}})\, (v_j^\dagger\,\proj{p}{0}{\gamma_5\Gamma}\,{v_{\!i}})\,,
\end{equation}
where $\mathcal{K}_{ij}(t,\!\vb*{p},\!\Gamma)$ is the convolution of the inner product of eigenvector pairs restricted at a certain momentum $\vb*{p}$, time slice $t$ and gamma structure $\Gamma$. As shown in Fig.~\ref{fig:corr}, this convolution depends primarily on the time separation $t$, Dirac structure $\Gamma$, and the eigenvalue-index separation $|i-j|/\sqrt{2}$, with only weak dependence on the individual indices. The real part dominates over the imaginary part in all cases, while diagonal contributions ($i{=}j$) can dominate over off-diagonal ones, as observed, for example, in the pseudoscalar--pseudoscalar channel (note the logarithmic scale).

\begin{figure}[t]
\centering
\includegraphics[width=0.98\linewidth]{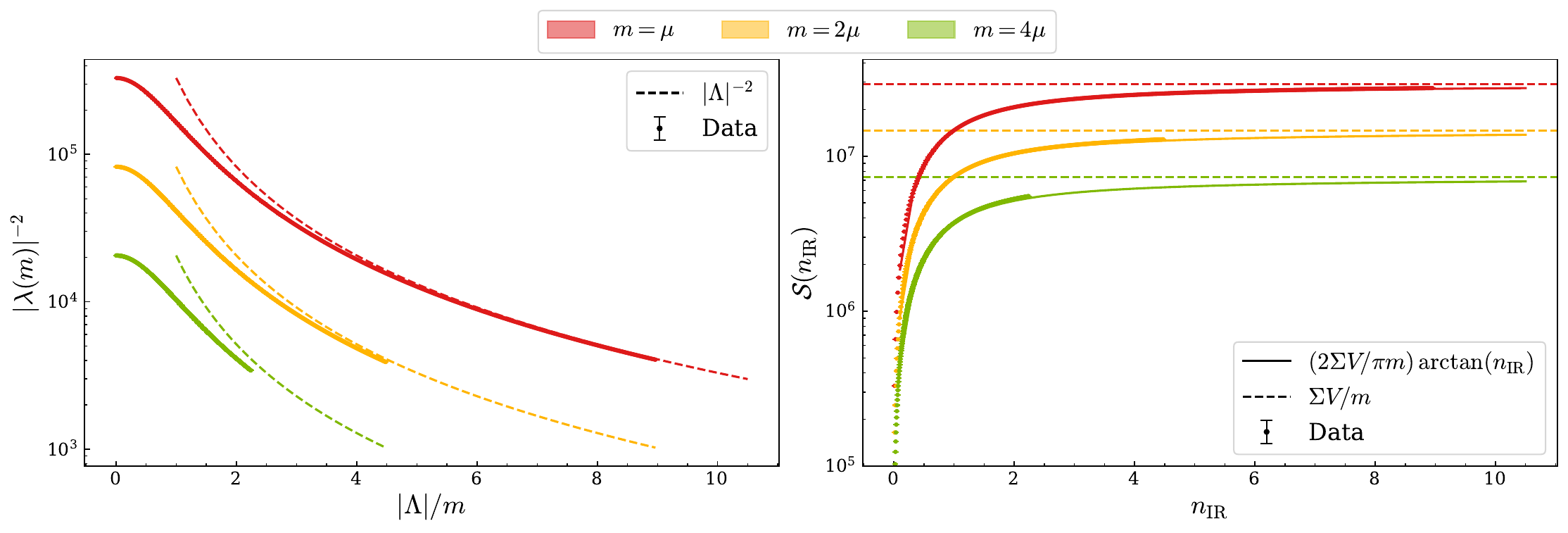}
\caption{\textit{Left:} Dependence on the valence quark mass $m$ of $|\lambda(m)|^{-2}$, which enters the sum over IR contributions to two-point quark-bilinear correlation functions in~Eq.~\eqref{eq:meson_corr_approx}. \textit{Right:} Sum of the contributions shown on the left over eigenvalues satisfying $\Lambda_i\leq\Lambda^{\IR}$, compared with the corresponding analytic prediction obtained by assuming a continuous spectrum as in~Eq.~\eqref{eq:sum_vs_int}.\label{fig:lambdamu_scal}}
\end{figure}

To study the dependence on the number of eigenvectors, $N^{\IR}_{\EV}$, we consider the incremental contribution from including the $n$-th eigenvector, defined as
\begin{align}\label{eq:meson_corr_IR_delta}
    \Delta C^{\IR}_n(t,\!\vb*{p},\!\Gamma;\mu) &\equiv\!\! \sum_{i, j =1}^{n} \frac{\mathcal{K}_{ij}(t,\!\vb*{p},\!\Gamma)}{\lambda_i(\mu)\lambda_j^*(\mu)}\,  -\!\sum_{i, j =1}^{n-1} \frac{\mathcal{K}_{ij}(t,\!\vb*{p},\!\Gamma)}{\lambda_i(\mu)\lambda_j^*(\mu)}  = \frac{\mathcal{K}_{nn}(t,\!\vb*{p},\!\Gamma)}{\Lambda_n^2+\mu^2} + 2\sum_{j =1}^{n-1} {\rm Re}\bigg(\frac{\mathcal{K}_{nj}(t,\!\vb*{p},\!\Gamma)}{\lambda_n(\mu)\lambda_j^*(\mu)}\bigg) \nonumber\\
    &= \frac{\mathcal{F}_{n}(t,\!\vb*{p},\!\Gamma)}{\Lambda_n^2+\mu^2} ~~\qq{with}~~ \mathcal{F}_{n}(t,\!\vb*{p},\!\Gamma) \equiv \sum_{j =1}^{n}(2-\delta_{nj})\,{\rm Re}\bigg(\frac{\lambda_n(\mu)}{\lambda_j(\mu)}\, \mathcal{K}_{nj}(t,\!\vb*{p},\!\Gamma)\bigg)\,,
\end{align}
so that summing $\Delta C^{\IR}_n$ up to $N^{\IR}_{\EV}$ recovers $C^{\IR}$:
\begin{equation}\label{eq:meson_corr_approx}
    C^{\IR}(t,\!\vb*{p},\!\Gamma;\!\mu)
= \sum_{n=1}^{N_{\EV}^\IR} \Delta C^{\IR}_n(t,\!\vb*{p},\!\Gamma;\mu) \;=\; \sum_{n=1}^{N_{\EV}^\IR} \frac{\mathcal{F}_{n}(t,\!\vb*{p},\!\Gamma)}{\Lambda_n^2+\mu^2} \;\simeq\; \frac{2\Sigma V}{\pi\mu}\int_{0}^{n_{\IR}}\frac{\mathcal{F}(x;t,\!\vb*{p},\!\Gamma)}{x^2+1} \,\dd{x}\,,
\end{equation}
where $x=|\Lambda|/\mu$. As shown in Fig.~\ref{fig:corr}, each $\Delta C^{\IR}_n$ is generally well approximated by a function $C/(\Lambda_n^2+\mu^2)$, indicating that in the continuous spectrum of the infinite volume, the sum can be approximated by an integral that, at leading order, we can approximate by $C/(x^2+1)$. Studying this integral yields
\begin{equation}\label{eq:sum_vs_int}
\mathcal{S}\big(n_{\down\IR}\big) \;\equiv\; 
\frac{2\Sigma V}{\pi\mu}\int_0^{n_{\IR}}\!\! \frac{1}{x^2+1}\, dx \;=\; \frac{2\Sigma V}{\pi\mu} \arctan\big(n_{\down\IR}\big)
\qquad\Longrightarrow\qquad
\mathcal{S}\left(\infty\right) 
\;=\; \frac{\Sigma V}{\mu}\,.
\end{equation}
Thus, as depicted in Fig.~\ref{fig:lambdamu_scal}, the infrared contribution converges as $1/n_{\IR}$, independently of the mass $\mu$, while its asymptotic value scales inversely with $\mu$. This motivates our choice in Eq.~\eqref{eq:IR_scaling} to scale the number of modes linearly with $\mu V$.

\section{Low-mode averaging via control variates}

In common LMA implementations~\cite{Neff:2001zr,Giusti:2004yp,DeGrand:2004qw,DeGrand:2005vb,Giusti:2005sx}, the IR part of the propagator is computed exactly, while the UV part is estimated stochastically using sources $\eta$. The resulting propagator estimator is then used to construct the correlation function computing term-by-term the resulting contributions:
\begin{equation}\label{eq:LMA_standard}
    S^\LMA_\eta = S^\IR + S^\UV\eta\eta^\dagger \qquad\Longrightarrow\qquad C^\LMA_\eta = C^\IR + \sum_iC^{\rm mix,i}_\eta + C^{\UV}_\eta\,,
\end{equation}
where the full LMA-improved correlation function involves $2^n$ terms, where $n$ is the number of contracted propagators: e.g., 4 terms for meson two-point functions, 8 terms for meson three-point and baryon two-point functions, and 16 terms for baryon three-point functions. In Ref.~\cite{Alexandrou:2026rca}, we demonstrate that the purely stochastic correlation function $C_\eta$ already captures all contributions of the LMA estimator except for the IR-improved term, finding that a more effective and general approach to apply LMA is through a control variate procedure:
\begin{equation}\label{eq:LMA_new}
    \boxed{C^\LMA_\eta (t) \equiv C_\eta(t) + \alpha(t)\Big( C^\IR_{\smaller{\rm impr.}}(t) - C^\IR_\eta(t)\Big)\qq{with} \alpha(t) = \frac{{\rm Cov}[C_\eta(t), C^\IR_\eta(t)]}{{\rm Var}[C^\IR_\eta(t)]}}
\end{equation}
where $C^\IR_{\smaller{\rm impr.}}$ is an improved estimator of the IR contribution, ideally computed exactly all-to-all, while $C^\IR_\eta$ is the corresponding stochastic estimate using the sources $\eta$. The coefficient $\alpha$ is chosen analytically to minimize the variance of the improved estimator, as in the standard control-variate method.
In Ref.~\cite{Alexandrou:2026rca}, we applied this approach with exact deflation to meson and baryon two-point functions, as well as baryon three-point function, demonstrating that $\alpha=1$ reproduces the standard estimator in Eq.~\eqref{eq:LMA_standard} without loss of information, while offering several implementation advantages summarized here in Sec.~\ref{sec:remarks}. Moreover, for approximate deflation, such as multigrid-based methods, control variates become essential for effective LMA. Here, we present only the meson results obtained with exact deflation; further details on the other applications are given in Ref.~\cite{Alexandrou:2026rca}.

\begin{figure}[t]
    \centering
    \includegraphics[width=0.9\textwidth]{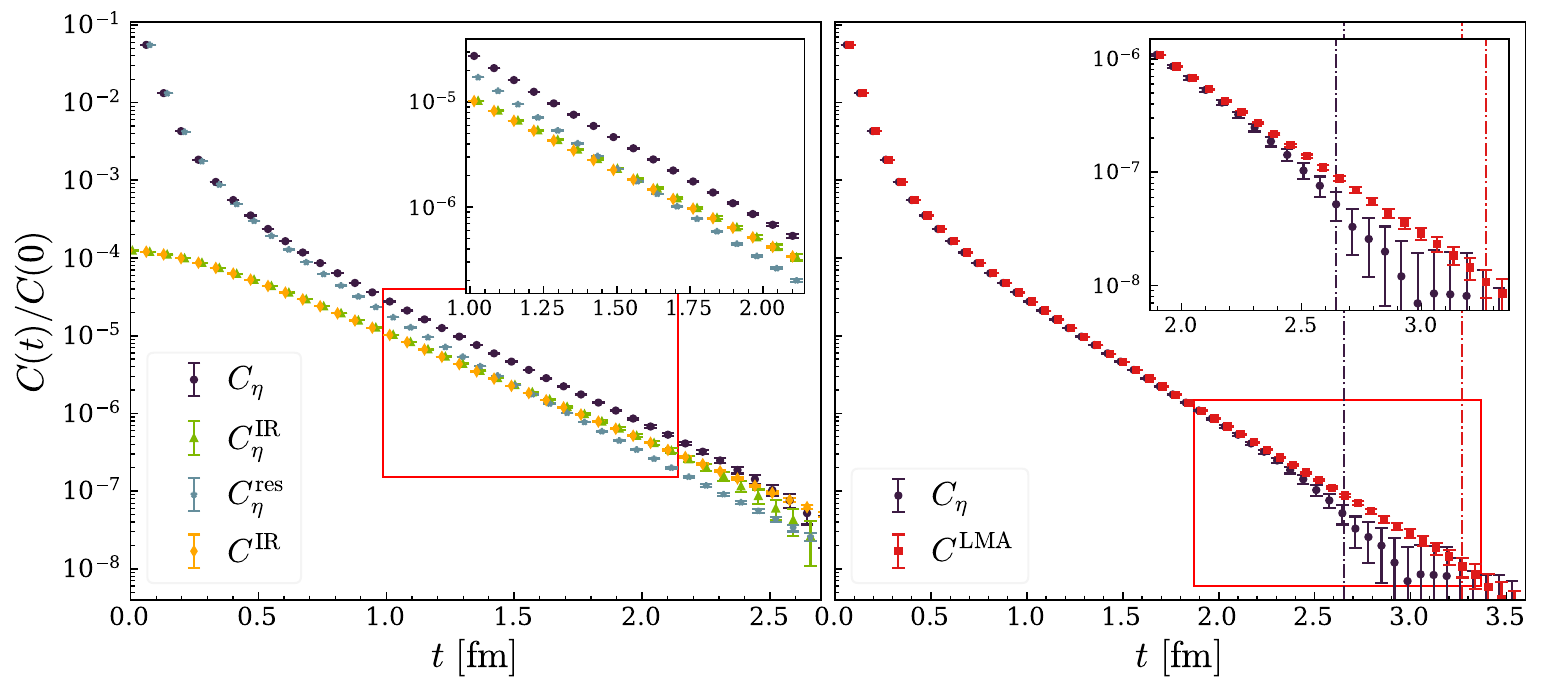}
    \caption{\label{fig:corr_gain_plot}
    Example of contributions involved in a two-point vector-vector correlator. The left panel shows the $C_\eta$, $C_{\eta}^{\IR}$ and $C^{\IR}$ contributions to $C_{\eta}^{\LMA}$ of Eq.~\eqref{eq:LMA_new}, as well the residual correlator $C_{\eta}^{\mathrm{res}}=C_\eta-C_{\eta}^{\IR}$, while the right panel shows the direct comparison between $C_\eta$ and $C_{\eta}^{\LMA}$. The dashed vertical lines represent the time slice where $30\%$ relative error is reached in both cases.
    }
\end{figure}

\begin{figure}
\centering
\includegraphics[width=1.0\textwidth]{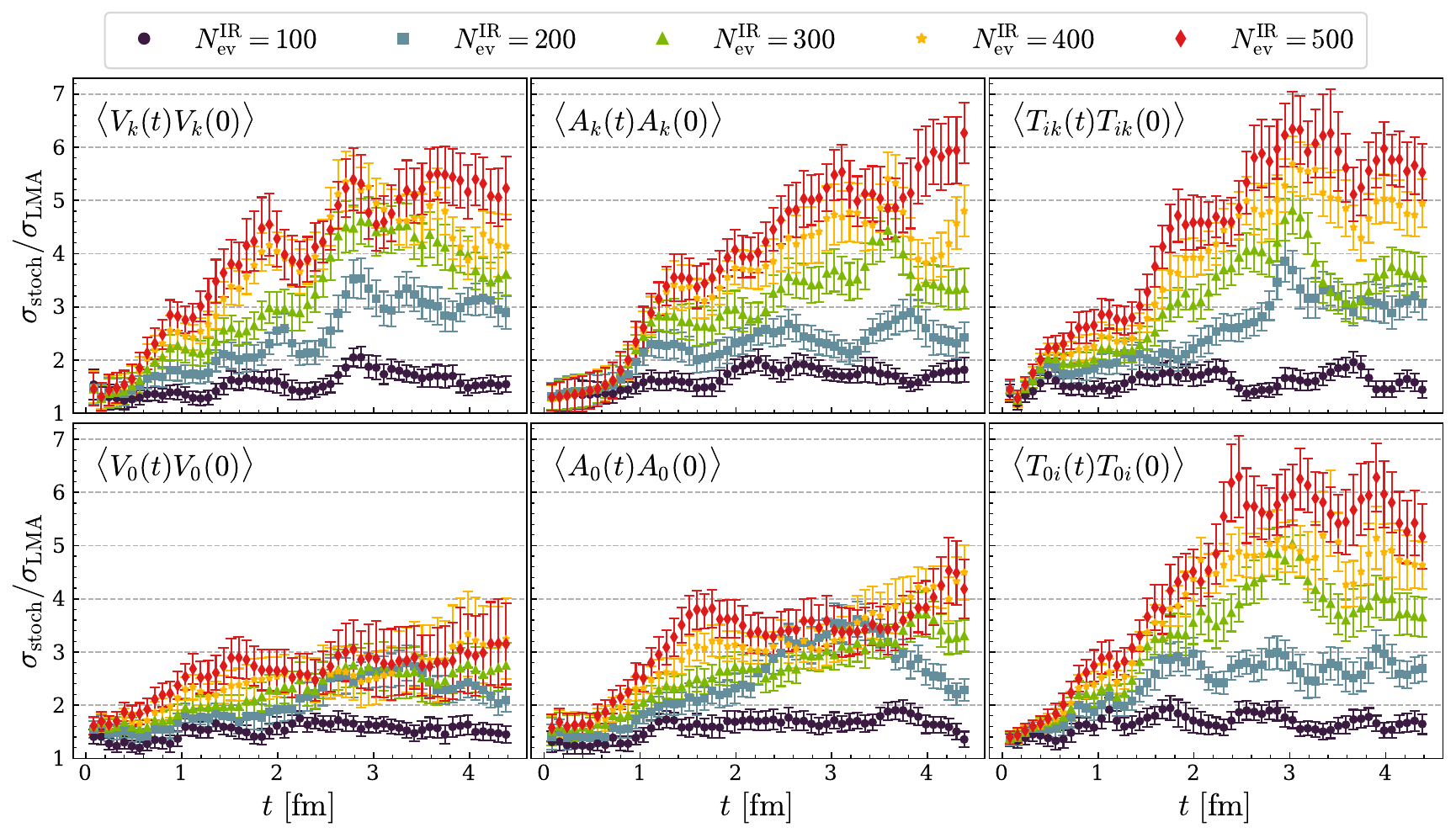}
\caption{\label{fig:gain_nvec}
Noise reduction achieved by LMA relative to purely stochastic estimates of two-point quark-bilinear correlation functions on the B64 ensemble ($64^3 \times 128$ lattice, with spatial extent $L = 5.1~\mathrm{fm}$). Each panel shows a different Dirac structure, with colours indicating the number of low modes used, $N_{\mathrm{ev}}^{\IR}$.}
\end{figure}

One key advantage of Eq.~\eqref{eq:LMA_new} is that it simplifies the interpretation of LMA performance by focusing on the purely IR contribution discussed in the previous section. To assess the impact on a correlation function, we consider two components: the residual contribution, $C_{\eta}^{\mathrm{res}}=C_\eta-C_{\eta}^{\IR}$, and the purely IR contribution. As illustrated in Fig.~\ref{fig:corr_gain_plot}, the onset of variance reduction is associated with the crossover region where the IR contribution begins to dominate over the residual. The location of this crossover depends strongly on the number of deflated eigenvectors, as shown in Fig.~\ref{fig:gain_nvec}. With only 100 eigenvectors, no significant gain is observed, as the IR contribution never dominates. It begins to dominate with around 200 eigenvectors, while the improvement appears to saturate for 400--500, consistent with the analysis of the IR contribution in the previous section.

\begin{figure}
\centering\includegraphics[width=1.0\textwidth]{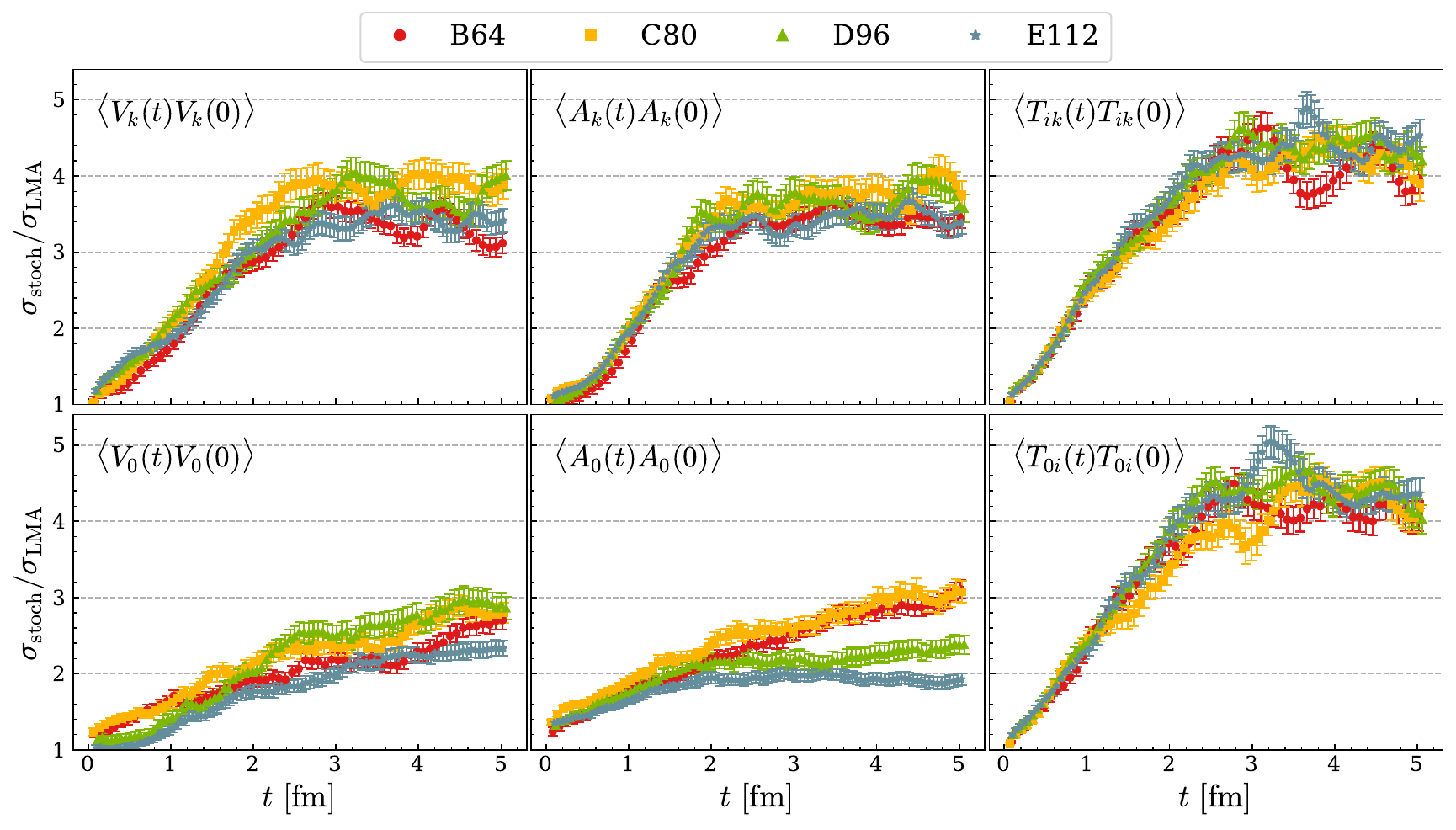}
\caption{\label{fig:gain_all}
Same as Fig.~\ref{fig:gain_nvec} but for the selected $N^\IR_\EV$ used in production across several physical point ensembles.
}
\end{figure}

Identifying this saturation point is essential for balancing computational cost and LMA performance, as computing and contracting eigenvectors is itself expensive, as discussed in the next section. We therefore use 400 low modes on the B64 ensemble and scale the number of eigenvectors with the physical volume across ensembles with pion masses of approximately $140$ MeV. As shown in Fig.~\ref{fig:gain_all}, this yields stable and consistent gains across most observables, with variance reduction factors of approximately $3.5$ for the vector and axial channels and $4$ for the tensor channel, corresponding to statistical gains of about $13$ and $16$, respectively. The temporal components of the vector and axial currents are exceptions, as they are related to the scalar and pseudoscalar channels through the CVC and PCAC relations, respectively. In these channels, the variance is known to saturate rapidly even with standard stochastic estimators, leaving less room for improvement from LMA.

\section{Summary Remarks}\label{sec:remarks}

To conclude, we summarise the main lessons from our work. 
First, based on the twisted-mass spectrum and the structure of IR correlation functions, we find that the number of eigenvectors should scale linearly with both the valence quark mass $\mu$ and the physical volume $V$, as in Eq.~\eqref{eq:IR_scaling}. Although derived for twisted-mass fermions, this scaling is expected to be more general, as the physics encoded in the IR spectrum should be independent of the lattice regularisation. This has two main consequences:
\begin{itemize}
    \item At fixed lattice spacing, the cost of computing the required eigenvectors scales as $V^2$ across lattice volumes, since both the computational cost per eigenvector and $N^\IR_\EV$ scale linearly with $V$. To mitigate this scaling, we also investigated multigrid-based LMA in Ref.~\cite{Alexandrou:2026rca}, following an approach distinct from other recent applications in Refs.~\cite{Frommer:2021tqd,Gruber:2024cos,Frommer:2025wew}.
    \item LMA is most effective for light quark masses and correlation functions involving relatively few propagators. Indeed, computing the IR contribution exactly requires $(N^\IR_\EV)^n$ contractions for a correlator involving $n$ propagators. As shown in Ref.~\cite{Alexandrou:2026rca}, this scaling is already prohibitive for baryon two-point functions, motivating instead a high-statistics stochastic estimate of the IR contribution using many sources.
\end{itemize}
Second, we advocate implementing LMA through the control-variate approach of Eq.~\eqref{eq:LMA_new}, which not only clarifies its impact, as discussed above, but also offers three major advantages:
\begin{itemize}
    \item It significantly reduces the number of terms that must be computed to construct the improved correlation function.
    \item It can further improve performance by optimising the control-variate coefficient, which is particularly important for inexact deflation.
    \item It decouples the computation of the full stochastic correlator $C_\eta$ from that of $(C^\IR,C_\eta^\IR)$, allowing them to be performed in separate runs provided the stochastic sources $\eta$ are reproducible. This is particularly advantageous for multigrid solvers, whose scalability is limited: $C_\eta$ can be computed on a small allocation in one run, while the IR contribution, which has greater memory demands but scales better, can be computed separately.
\end{itemize}

\setlength{\parskip}{0pt}
\section*{Acknowledgements}
C.~A and  A.~E, and S.~B. acknowledge, respectively, support from the projects EXCELLENCE/0524/0459 (IMAGE-N) and EXCELLENCE/0524/0017 (MuonHVP), co-financed by the European Regional Development Fund and the Republic of Cyprus through the Research and Innovation Foundation within the framework of the Cohesion Policy Programme “THALIA 2021-2027”.
R.~F. and F.~M. are supported by the Italian Ministry of University and Research (MUR) under the grant PNRR-M4C2-I1.1-PRIN 2022-PE2 Non-perturbative aspects of fundamental interactions, in the Standard Model and beyond F53D23001480006 funded by E.U.- NextGenerationEU. 
C.S. is supported under the AQTIVATE EJD from the European Union’s research and innovation programme under the Marie Skłodowska-Curie Doctoral Networks action and Grant Agreement No 101072344.
 We gratefully acknowledge CINECA and the EuroHPC Joint Undertaking for granting access to the Leonardo Supercomputer. Computing time on Leonardo Booster was allocated through the Extreme Scale Access Call (grant EHPC-EXT-2024E01-027 and EHPC-EXT-2024E02-110), and additional GPU resources were provided under the INFN-LQCD123 initiative.

\bibliography{refs}
\bibliographystyle{JHEP}

\end{document}